\documentclass[aps,prd,11pt,twocolumn,superscriptaddress,
            floatfix,nofootinbib,longbibliography,reprint]{revtex4-2}

\usepackage{graphicx}  % needed for figures
\graphicspath{{./figures/}}
\usepackage{bm}        % for math
\usepackage{amssymb}   % for math
\usepackage{amsmath}
\usepackage{mathrsfs}
\usepackage{relsize}
\usepackage[caption=false]{subfig}
\usepackage{mathtools}
\usepackage{xspace}
\usepackage{orcidlink}
\usepackage{soul}
\usepackage{enumitem}
\usepackage[final]{microtype}
\usepackage{multirow}
\usepackage{tabularx}
\usepackage{booktabs}

\usepackage{xcolor}
\usepackage{hyperref} % For handling hyperlinks and citation colors
\definecolor{dodgerblue}{HTML}{1E90FF}
\definecolor{DARK_ORANGE}{HTML}{FF5B00}
\definecolor{DARK_GREEN}{HTML}{02590F}
\definecolor{DARK_RED}{HTML}{B22222}
\definecolor{LIGHTER_DARK_RED}{HTML}{C86B6B}
\definecolor{dodgerblue}{HTML}{1E90FF}
\hypersetup{colorlinks=true, citecolor=DARK_RED,  urlcolor=dodgerblue, linkcolor=blue, pdfpagemode=FullScreen}

\newcommand{\orcidicon}[1]{\href{https://orcid.org/#1}{\includegraphics[height=\fontcharht\font`\B]{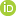}}}

\newcommand{\phXPHM}{\mbox{\textsc{IMRPhenomXPHM}}\xspace}

\newcommand{\bilby}{\textsc{Bilby}\xspace}

\newcommand{\dynesty}{\textsc{Dynesty}\xspace}

\begin{document}
\title{Parameterized Kerr Hypothesis Testing across Alternative Spacetime Metrics using GW230627 and GW250114}

\author{Debtroy Das~\orcidlink{0009-0005-8097-7923}}
\email{debtroyd@ucas.ac.cn}
\affiliation{International Centre for Theoretical Physics Asia-Pacific (ICTP-AP), University of Chinese Academy of Sciences (UCAS), Beijing 100190, China.}
\affiliation{Taiji Laboratory for Gravitational Wave Universe (Beijing/Hangzhou), University of Chinese Academy of Sciences (UCAS), Beijing 100190, China.}

\author{Zhe Zhao~\orcidlink{0000-0003-0979-2617}}
\email{zzhao24@m.fudan.edu.cn}
\affiliation{Center for Astronomy and Astrophysics, Department of Physics, Fudan University, Shanghai 200438, China}

\author{Swarnim~Shashank~\orcidlink{0000-0003-3402-7212}}
\email{swarnim.shashank@astro.uni-tuebingen.de}
\affiliation{Institut f\"ur Astronomie und Astrophysik, Eberhard-Karls Universit\"at T\"ubingen, D-72076 T\"ubingen, Germany}
\affiliation{College of Fellows, Eberhard-Karls Universit\"at T\"ubingen, D-72070 T\"ubingen, Germany}

\author{Cosimo~Bambi~\orcidlink{0000-0002-3180-9502}}
\email[Corresponding author: ]{bambi@fudan.edu.cn}
\affiliation{Center for Astronomy and Astrophysics, Department of Physics, Fudan University, Shanghai 200438, China}
\affiliation{Institute for Advanced Studies, New Uzbekistan University, Tashkent 100007, Uzbekistan}

\date{\today}

\begin{abstract}

The gravitational field surrounding an astrophysical black hole should be approximated well by the Kerr metric. Any possible deviations from the Kerr spacetime around black holes serve as a test of the nature of gravity in the strong-field regime and of the predictions of General Relativity. In this work, we test the Kerr hypothesis against a broad class of stationary, axisymmetric non-Kerr spacetimes using gravitational-wave observations from binary black hole inspirals. We analyze eleven parametric black hole metrics: Kerr-Newman, Bardeen, asymptotically safe gravity, loop quantum gravity, non-commutative geometry, Kerr-Sen, Ghosh-Kumar, Kazakov-Solodukhin, and regular black holes (Ghosh, Tinchev, and Balart-Vagenas). For each spacetime, we compute the leading-order non-Kerr modifications to the inspiral phase within the parametrized post-Einsteinian (ppE) framework. Applying a modified \textsc{IMRPhenomXPHM} waveform family within a Bayesian parameter estimation pipeline in \bilby, we analyze the binary black hole events GW230627\_015337 and GW250114\_082203. Our analysis yields stringent constraints on the deformation parameters, and in all cases, the posterior distributions are consistent with the Kerr metric ($\delta = 0$). We present updated bounds at the 90\% credible level that improve the previous inspiral constraints and discuss the complementary reach of gravitational-wave inspiral tests relative to electromagnetic probes such as X-ray reflection spectroscopy and radio interferometry.
\end{abstract}

\maketitle

\section{\label{sec:1}Introduction}

The direct detection of gravitational waves (GWs) by the LIGO--Virgo--KAGRA (LVK) collaboration has opened a new window onto compact objects and strong-field gravity in the dynamic regime~\cite{LIGOScientific:2016aoc,LIGOScientific:2016lio,LIGOScientific:2016dsl}. The fourth Gravitational-Wave Transient Catalog (GWTC-4) reported 128 new compact binary merger candidates from the first part of the fourth observing run (O4a)~\cite{LIGOScientific:2025slb}. The fifth catalog, GWTC-5.0, extends the dataset by including events from the second part of the run, O4b, adding 161 new significant candidates and bringing the total to 390~\cite{LIGOScientific:2026sit,LIGOScientific:2026wfs}. These catalogs are vital for astrophysics, since they constrain the population properties, formation channels, and cosmic merger history of compact binaries as well as test of General Relativity (GR)~\cite{LIGOScientific:2025pvj,LIGOScientific:2026ctl,LIGOScientific:2025jau,LIGOScientific:2026oim,LIGOScientific:2026wpt,LIGOScientific:2026fcf,LIGOScientific:2026qni}. The improved detector sensitivity has produced some events with exceptionally high signal-to-noise ratio (SNR). The loudest is GW250114\_082203, with a network SNR of $\sim 80$~\cite{LIGOScientific:2025rid,LIGOScientific:2026wfs}. Such events enable precision tests of gravity in the strong and highly dynamical regime~\cite{LIGOScientific:2025rid,LIGOScientific:2025wao}.

Within GR, astrophysical black holes (BHs) are expected to be described with high accuracy by the Kerr metric, which is fully specified by the BH mass and spin~\cite{Bambi:2025opd,Bambi:2017khi}. This is the Kerr hypothesis. Any statistically significant deviation from it would point to physics beyond GR or to exotic compact objects\footnote{Deviations from the Kerr metric due to a non-vanishing electric charge~\cite{Bambi:2008hp} or the presence of an accretion disk~\cite{Bambi:2014koa} are expected to be completely negligible, and indeed impossible even to measure, for the vast majority of black holes.}. GR tests can be broadly divided into theory-specific and theory-agnostic approaches~\cite{Bambi:2017khi}. The latter approach is commonly implemented in parametrized tests of GR using GWs such as the parametrized post-Einsteinian (ppE) formalism~\cite{Yunes:2009ke,Nissanke:2004er,Cardenas-Avendano:2019zxd,LIGOScientific:2026fcf}, in which deviations from GR enter the GW phase as additional terms at different post-Newtonian (PN) orders. The inspiral regime is well-suited to this strategy, because the PN expansion gives an analytic description of the phase and links its coefficients to the conservative and dissipative dynamics of the binary~\cite{Blanchet:2013haa}. The LVK collaboration has applied such tests to successive catalogs and has found no evidence of deviations from GR~\cite{LIGOScientific:2020tif,LIGOScientific:2021sio,LIGOScientific:2026fcf}. Bounds on phase coefficients can also be mapped onto specific BH spacetimes, which turns a generic constraint into a constraint on the deformation parameter of a particular non-Kerr metric~\cite{Cardenas-Avendano:2019zxd,Shashank:2021giy,Zhao:2025mwq}.

Expressing these bounds in terms of the parameters of specific metrics offers an additional advantage. It allows a direct comparison with constraints on the same metrics from electromagnetic (EM) observations. The Kerr hypothesis is also tested with X-ray and horizon-scale imaging data. In X-ray reflection spectroscopy and continuum-fitting, the spectrum of the accretion disk around stellar-mass and supermassive BHs is compared with models computed in non-Kerr backgrounds~\cite{Bambi:2017khi,Bambi:2022dtw,Bambi:2016sac,Abdikamalov:2019yrr,Abdikamalov:2020oci,Cao:2017kdq,Tripathi:2019bya,Tripathi:2020yts}. These methods have produced bounds on several of the metrics studied in this paper, for example asymptotically safe gravity from GRS~1915+105~\cite{Zhou:2020eth}, Kerr-Sen from EXO~1846--031~\cite{Tripathi:2021rwb}, and Bardeen from the thermal spectrum of Cygnus~X-1~\cite{Bambi:2014nta}. The Event Horizon Telescope (EHT) observations of M87$^*$ and Sagittarius~A$^*$ constrain the shadow size, which has also been translated into bounds on some BH metrics~\cite{EventHorizonTelescope:2022xqj,Vagnozzi:2022moj,EventHorizonTelescope:2020qrl,Afrin:2022ztr}. 

The three astronomical messengers differ in the physical systems they probe and the observables they measure. X-ray and BH imaging test the stationary geometry of a single accreting BH through the motion of matter and photons in the strong-field region close to the compact object. In contrast, GWs probe the dynamics of the binary. The BH masses and the systematic uncertainties are also different. X-ray can test both stellar-mass and supermassive BHs; BH imaging is limited to the supermassive BHs M87$^*$ and Sagittarius~A$^*$; gravitational waves can currently probe only stellar-mass BHs. A direct comparison among these three methods would only be possible within a specific theory of gravity and for the same astrophysical object, as, potentially, different BHs may have different deviations from the Kerr solution~\cite{Das:2026vza}.

The present work follows up on two recent studies. In the first, Ref.~\cite{Zhao:2025mwq}, we computed the leading-order inspiral phase corrections for twelve BH spacetimes beyond GR, using the effective one-body formalism and the ppE framework. These spacetimes are the Kerr-Newman~\cite{Kerr:1963ud,Newman:1965tw,Gupta:2021rod}, Bardeen~\cite{bardeen1968non,Ayon-Beato:2000mjt,Ayon-Beato:2004ywd,Maluf:2018ksj,Bambi:2013ufa}, asymptotically safe gravity~\cite{Bonanno:2000ep,Torres:2017gix}, loop quantum gravity~\cite{Bodendorfer:2019nvy,Bodendorfer:2019jay,Brahma:2020eos}, non-commutative geometry~\cite{Nozari:2008rc,Anacleto:2019tdj,AraujoFilho:2024rss}, Kerr-Sen~\cite{Gross:1984dd,Sen:1992ua}, Ghosh-Kumar~\cite{Ghosh:2021clx}, Kazakov-Solodukhin~\cite{Kazakov:1993ha,Kocherlakota:2020kyu,Xu:2021lff}, Ghosh regular~\cite{Ghosh:2014pba,Culetu:2014lca}, Tinchev~\cite{Tinchev:2015apf}, Einstein-Born-Infeld~\cite{CiriloLombardo:2004qw,Atamurotov:2015xfa,Hoffmann:1935ty,Chruscinski:2000zm}, and Balart-Vagenas BHs~\cite{Balart:2014cga}, each with a single deformation parameter. The Einstein-Born-Infeld metric is a special case of the Balart-Vagenas class, and its phase correction coincides with the Balart-Vagenas case. The constraints were obtained by mapping the publicly released LVK posterior samples of the ppE parameters $\delta\varphi_i$ for GW170608 onto the deformation parameter of each metric, restricting the samples to positive values of the deformation parameter and, where theory provides it, to values below the extremal limit. These GW bounds were then compared with the available EHT and X-ray results. In the second study, Ref.~\cite{Das:2026zyt} and ~\cite{Das:2024mjq}, we considered the Johannsen metric~\cite{Johannsen:2013szh} and incorporated the non-Kerr phase corrections directly into a frequency-domain waveform based on \phXPHM~\cite{Pratten:2020ceb}. We then performed Bayesian parameter estimation with \bilby~\cite{Ashton:2018jfp} on a selected set of GWTC-4 events. In that analysis, GW230627\_015337 provided the tightest GW constraint on the deformation parameter $\alpha_{13}$ in GWTC-4, improving on GW170608, the best event in GWTC-3. The bound on $\alpha_{13}$ is now comparable to the best X-ray constraints from stellar-mass BHs~\cite{Das:2026zyt}.

Ref.~\cite{Zhao:2025mwq} covers the set of BH metrics, but its bounds rely on posterior samples released for an older event, GW170608, and for some metrics, the EM constraints were stronger than the GW ones. Ref.~\cite{Das:2026zyt} shows that louder and more recent events can infer tighter constraints. It also offers a methodological difference that suits our purpose. The non-Kerr term is modeled directly in the waveform, and the deformation parameter is sampled together with the other binary parameters. The prior can therefore be specified at the sampling stage, with $\delta>0$ and, for those metrics where theory provides one, an upper bound set by the extremal limit proposed in the respective theories, instead of imposing truncation of the existing posteriors provided by LVK. 

We combine the two studies in our present work. We take the theoretical framework and eleven of the twelve metrics of Ref.~\cite{Zhao:2025mwq} (the Einstein-Born-Infeld case is covered by the more general Balart-Vagenas class, see Sec.~\ref{sec:2}) and apply the analysis methodology of Ref.~\cite{Das:2026zyt} to GW230627\_015337 and to GW250114\_082203~\cite{LIGOScientific:2026sit,LIGOScientific:2026wfs}. For each metric, the leading-order non-Kerr phase correction is implemented in the waveform model, and the constraints on all eleven deformation parameters are obtained from the posteriors of the Bayesian analysis.

The paper is organized as follows. In Sec.~\ref{sec:2}, we review the BH metrics and summarize the calculation of the GW phase corrections in the ppE framework. Sec.~\ref{sec:3} and ~\ref{sec:4} describe the Bayesian inference setup and present the constraints from GW230627\_015337 and GW250114\_082203. We conclude the paper with a discussion in Sec.~\ref{sec:4}.

\section{\label{sec:2}Black Hole Metrics and GW Phase Calculations}

We model deviations from the Kerr metric through their effect on the GW phase in the inspiral, within the ppE framework \cite{Yunes:2009ke,Cardenas-Avendano:2019zxd}. We follow the calculations of Ref.~\cite{Shashank:2021giy,Das:2024mjq,Das:2026zyt,Zhao:2025mwq}. In the frequency domain, the phase is written as the sum of the GR contribution and a non-Kerr correction,
\begin{equation}
\Psi_{\rm GW}(f)=\Psi^{\rm GR}_{\rm GW}(f)+\Psi^{\rm NK}_{\rm GW}(f), \qquad \Psi^{\rm NK}_{\rm GW}=\beta\,u^{b},
\label{eq:ppE}
\end{equation}
where $u=\eta^{3/5}\pi m f$, $m$ is the total mass, and $\eta$ is the symmetric mass ratio. A deviation entering at $i/2$ PN order has
\begin{equation}
\beta=\frac{3}{128}\,\varphi_i\,\delta\varphi_i\,\eta^{-i/5}, \qquad b=\frac{i-5}{3},
\label{eq:beta}
\end{equation}
where $\varphi_i$ is the GR PN phase coefficient and $\delta\varphi_i$ its fractional deviation. For each metric, the leading-order correction is obtained as in Ref.~\cite{Zhao:2025mwq}. The conservative dynamics are computed with the effective one-body formalism, using the equatorial circular geodesics of the deformed Kerr-like metric. The dissipative sector is assumed to be given by GR, namely the quadrupole formula. Under this assumption, the correction can be written in the form of Eq.~(\ref{eq:ppE}), and the deformation parameter $\delta$ is related to the ppE parameter by $\delta=K\varphi_i\delta\varphi_i$, where $K$ is a constant that depends on the metric. In this work, we incorporate $\Psi^{\rm NK}_{\rm GW}$ directly in the \phXPHM waveform model and sample $\delta$ via Bayesian inference.

We consider eleven rotating spacetimes, each with a single deformation parameter $\delta$. All reduce to the Kerr metric for $\delta=0$. Most of them are obtained from a static solution with the Newman-Janis algorithm (see Ref.~\cite{Zhao:2025mwq} for a more comprehensive reading). We list each metric with its leading-order phase correction and the theoretical range of its parameter.

\begin{itemize}
\item \textbf{Kerr-Newman}~\cite{Kerr:1963ud,Newman:1965tw}: Kerr BH with a charge $q$, treated as a "dark" charge with no electromagnetic effects \cite{Gupta:2021rod}. The charge adds a $q^2m^2/r^2$ term to the metric, which acts as a repulsive correction to the gravitational attraction and shrinks the horizon. It enters at 1PN, with $\Psi^{\rm NK}_{\rm GW}=-\frac{5}{48}\,q^2\,\eta^{-2/5}u^{-1}$. The absence of naked singularities requires $a^2+q^2m^2<m^2$, and we use $0<q^2<1$.

\item \textbf{Bardeen}~\cite{bardeen1968non,Ayon-Beato:2000mjt,Ayon-Beato:2000mjt}: regular BH with a de Sitter core and a magnetic charge $q$, so the curvature singularity is replaced by a regular center. The deviation from Kerr falls as $r^{-3}$ in the metric and is therefore a 2PN effect, $\Psi^{\rm NK}_{\rm GW}=-\frac{225}{64}\,q^2\,\eta^{-4/5}u^{-1/3}$. Regularity requires $q\le\sqrt{16/27}\approx0.77$.

\item \textbf{Asymptotically safe gravity}~\cite{Bonanno:2000ep,Torres:2017gix}: Schwarzschild metric with a running gravitational constant from the renormalization group flow, with parameter $\tilde\omega$. The effective gravitational coupling weakens at short distances, which makes the metric regular at the center and gives a 2PN correction, $-\frac{75}{32}\,\tilde\omega\,\eta^{-4/5}u^{-1/3}$. The BH has two horizons for $0<\tilde\omega<1$.

\item \textbf{Loop quantum gravity}~\cite{Bodendorfer:2019jay,Bodendorfer:2019nvy,Brahma:2020eos}: quantum-corrected BH with a symmetric bounce, in which the singularity is replaced by a transition from a BH to a white hole. The parameter $A_\lambda$ is tied to the quantum-gravity length scale that controls the bounce. The correction enters at 1PN, $-\frac{5}{8}\,A_\lambda\,\eta^{-2/5}u^{-1}$, with $A_\lambda>0$.

\item \textbf{Non-commutative geometry}~\cite{Nozari:2008rc,AraujoFilho:2024rss}: non-commutativity of spacetime is modelled by smearing the point-like source with a Lorentzian mass distribution of width set by $\vartheta>0$. This removes the point-like singularity, and the deviation grows with the size of the smearing. In this case, $\Psi^{\rm NK}_{\rm GW}=-\frac{5}{6\sqrt{\pi}}\sqrt{\vartheta}\,\eta^{-2/5}u^{-1}$ (1PN).

\item \textbf{Kerr-Sen}~\cite{Sen:1992ua}: rotating BH of the low-energy limit of heterotic string theory, with a dilaton and an axion field. The parameter $r_\alpha$ is a charge-like quantity that combines the electric charge and the dilaton charge, and it changes the horizon structure and the location of the innermost stable circular orbit. The non-Kerr phase term is $-\frac{405}{128}\,r_\alpha\,\eta^{-4/5}u^{-1/3}$ (2PN), with $0<r_\alpha<2$.

\item \textbf{Ghosh-Kumar}~\cite{Ghosh:2021clx}: BH with a modified mass function that tames the metric functions near $r=0$, although a scalar polynomial singularity remains. The parameter $g>0$ sets the scale of the short-distance modification, and the effect on the orbital dynamics is a 2PN correction, $-\frac{75}{64}\,g^2\,\eta^{-4/5}u^{-1/3}$.

\item \textbf{Kazakov-Solodukhin}~\cite{Kazakov:1993ha,Xu:2021lff}: Schwarzschild BH deformed by quantum fluctuations of the metric and matter fields in a string-inspired model. The deformation $b>0$ has the opposite sign to a charge-like term in the metric, which is why its phase correction, $+\frac{5}{96}\,b^2\,\eta^{-2/5}u^{-1}$, has the opposite sign to those of Kerr-Newman or Ghosh regular. It enters at 1PN.

\item \textbf{Ghosh regular}~\cite{Balart:2014cga,Ghosh:2014pba}: phenomenological regular BH with mass function $m(r)=me^{-hm/r}$, with $h>0$. The mass at radius $r$ is reduced relative to $m$, thereby weakening gravity near the center and producing a regular core. The additional phase term is $-\frac{5}{24}\,h\,\eta^{-2/5}u^{-1}$ (1PN).

\item \textbf{Tinchev}~\cite{Tinchev:2015apf}: regular BH with mass function $m(r)=me^{-jm^2/r^2}$, with $j>0$. It is similar to the Ghosh regular BH, but the suppression of the effective mass is concentrated at smaller radii, so the effect appears later in the PN expansion, at 2PN. For this metric, $\Psi^{\rm NK}_{\rm GW}=-\frac{75}{32}\,j\,\eta^{-4/5}u^{-1/3}$.

%\item \textbf{Einstein-Born-Infeld}~\cite{Hoffmann:1935ty,CiriloLombardo:2004qw,Atamurotov:2015xfa}: BH of Einstein gravity coupled to Born-Infeld nonlinear electrodynamics, with charge $Q>0$. The nonlinearity removes the divergence of the electric field at the center. At large distances, the solution is the same as for a charged BH, so it gives the same leading correction as Kerr-Newman, $-\frac{5}{48}\,Q^2\,\eta^{-2/5}u^{-1}$ (1PN).

\item \textbf{Balart-Vagenas}~\cite{Balart:2014cga,Ayon-Beato:2000mjt}: family of regular BHs from nonlinear electrodynamics coupled to GR, built from different mass functions, with parameter $q>0$. It is a more general class that also covers the BHs of Einstein-Born-Infeld theory~\cite{Hoffmann:1935ty,CiriloLombardo:2004qw,Atamurotov:2015xfa}, in which Einstein gravity is coupled to Born-Infeld nonlinear electrodynamics and the nonlinearity removes the divergence of the electric field at the center. At large distances, these solutions behave as a charged BH, so all the mass functions give the same leading correction, $-\frac{5}{48}\,q^2\,\eta^{-2/5}u^{-1}$ (1PN). Therefore, we test only the Balart-Vagenas case, which also represents the Einstein-Born-Infeld metric.
\end{itemize}

Six of the metrics enter at 1PN ($i=2$, $b=-1$) and five at 2PN ($i=4$, $b=-1/3$). Metrics with the non-Kerr GW phase terms at the same PN order differ only in their respective numerical coefficients, so the data constrain the same ppE coefficient. The theoretical upper bounds mentioned above, and the positive nature of all deformation parameters, define the prior ranges used in Sec.~\ref{sec:3}.

%\section{\label{sec:3}Data Analysis \& Results}
\section{\label{sec:3}Data Analysis}
\subsection{Events and data}
For this study, we consider two binary black hole (BBH) events from the most recent LVK catalogs, GW230627\_015337 from GWTC-4~\cite{LIGOScientific:2025slb} and GW250114\_082203 from GWTC-5.0 \cite{LIGOScientific:2026sit,LIGOScientific:2026wfs}. Both satisfy the selection criteria of Ref.~\cite{Das:2026zyt}, namely a detector-frame total mass $M<80 M_\odot$, a network SNR above 10, and a spin-precession parameter $\chi_{\rm p}<0.5$. 

Since our method focuses only on the inspiral phase, we choose GW230627\_015337, which is best suited to it. GW230627\_015337 is a low-mass system with source-frame component masses, $m_1 = 8.4\,M_\odot$ and $m_2 = 5.74\,M_\odot$. This results in a long inspiral within the detectors' sensitive band. It provided the tightest GW constraint on the Johannsen parameter $\alpha_{13}$ in GWTC-4 \cite{Das:2026zyt}. GW250114\_082203 is the loudest GW signal observed to date, with a network SNR of about $\sim 80$ \cite{LIGOScientific:2025rid,LIGOScientific:2026sit,LIGOScientific:2026wfs}. It was produced by the coalescence of two BHs with nearly equal masses of about $34\,M_\odot$ and $32\,M_\odot$, comparable to GW150914~\cite{LIGOScientific:2016emj}, with small spins and negligible eccentricity. Our approach relies on the quasi-circular description of the inspiral, which is most reliable for binaries with comparable component masses. Asymmetric systems and systems with large precessing spins exhibit amplitude and phase modulations and significant higher-order harmonics, which can be strongly degenerate with the ppE phase corrections. Both GW230627\_015337 and GW250114\_082203 avoid these issues, hence reducing the systematic modeling errors in our constraints. Both events have been subject to several tests of GR~\cite{LIGOScientific:2025rid,LIGOScientific:2026fcf,LIGOScientific:2026wpt,LIGOScientific:2026qni,LIGOScientific:2026oim,LIGOScientific:2025wao,Chung:2026eph,Yang:2025ror,Andres-Carcasona:2025bni,Liang:2026rzy}. 

We use real data strains made publicly available through the Gravitational Wave Open Science Center (GWOSC)~\cite{LIGOScientific:2025snk,LIGOScientific:2026jgl} from the observations of the LIGO-Hanford (H1) and LIGO-Livingston (L1) detectors~\cite{LIGOScientific:2014pky}. We take the strain from the channels H1:GDS-CALIB\_STRAIN\_CLEAN\_AR and L1:GDS-CALIB\_STRAIN\_CLEAN\_AR. The attribute CLEAN means that noise subtraction has been applied to the data~\cite{Vajente:2019ycy,LIGO:2021ppb}, and AR (Analysis Ready) means that the channel contains only data from times suitable for analysis. 

\subsection{Bayesian inference}
We infer the binary source parameters and the deformation parameters with Bayesian inference~\cite{box2011bayesian,Veitch:2009hd,Romero-Shaw:2020owr}. For GW data $d$ and a set of model parameters $\bm{\theta}$, Bayes' theorem gives the posterior distribution as
\begin{equation}
   \label{eq:bayesian}
 p ( \bm{\theta} \mid d) \propto \mathcal{L}(d \mid \bm{\theta}) \, \pi_{\rm PE} (\bm{\theta}), 
\end{equation} 
where $\pi_{\rm PE} (\bm{\theta})$ is the prior and $\mathcal{L}(d \mid \bm{\theta})$ is the likelihood. The vector $\bm{\theta}$ contains the usual BBH parameters (masses, spins, distance, and so on) together with the non-Kerr deformation parameter $\delta$s. The likelihood is the probability of observing the data $d$ if the signal is described by the waveform model with parameters $\bm{\theta}$~\cite{Veitch:2009hd}, and it takes the form
\begin{equation}
    \mathcal{L}(d \mid \bm{\theta}) \propto \exp \left(-\sum_{k} 
\frac{2 \left| d_{k}-h_{k}(\bm{\theta}) \right|^{2}}{T S_{k}} 
\right),
\end{equation}
where $h(\bm{\theta})$ is the BBH waveform for parameters $\bm{\theta}$, $T$ is the duration of the analyzed data segment, and $S_{k}$ is the noise power spectral density (PSD) of the detector. The index $k$ labels the frequency bins of the data, the waveform, and the PSD.

Bayesian parameter estimation was performed with \bilby~\cite{Ashton:2018jfp} using the \dynesty nested-sampling algorithm~\cite{Speagle:2019ivv}. The prior ranges for the chirp mass, mass ratio, and the bounds on component masses of each event are given in Table~\ref{tab:priors}. For the other standard BBH parameters, we adopt priors consistent with those of the LVK analyses~\cite{Romero-Shaw:2020owr,Ashton:2018jfp}. 
%The mathematical formulation of Bayesian inference is provided in Appendix~\ref{sec:A}. 

\begin{table}[ht]
\caption{Priors on the mass parameters for the two events. $\mathcal{M}$ is the detector-frame chirp mass, $q=m_2/m_1\le 1$ is the mass ratio, and $m_1$, $m_2$ are the detector-frame component masses.}
\label{tab:priors}
\centering
\begin{tabular}{llcc}
\hline\hline
Parameter & Prior/Bound & GW230627 & GW250114 \\
\hline
$\mathcal{M}$ ($M_\odot$) & Uniform Prior & [6.2,6.6] & [25,35] \\
$q$ & Uniform Prior & [0.2,1] & [0.2,1] \\
$m_1$ ($M_\odot$) & Constraint & [3,30] & [10,80] \\
$m_2$ ($M_\odot$) & Constraint & [3,30] & [10,80] \\
\hline\hline
\end{tabular}
\end{table}

\begin{table}[ht]
\caption{Priors on the deformation parameters. All priors are uniform and all parameters are positive. The upper bound is set by theory for four of the eleven metrics (Kerr-Newman, Bardeen, asymptotically safe gravity, and Kerr-Sen).}
\label{tab:deltapriors}
\centering
\begin{tabular}{lcc}
\hline\hline
BH metric & Parameter & Prior range \\
\hline
Kerr-Newman & $q^2$ & $0<q^2<1$ \\
Bardeen & $q^2$ & $0<q^2<16/27$ \\
Asymptotically safe gravity & $\tilde\omega$ & $0<\tilde\omega<1$ \\
Loop quantum gravity & $A_\lambda$ & $0<A_\lambda<1$ \\
Non-commutative geometry & $\sqrt{\vartheta}$ & $0<\sqrt{\vartheta}<1$ \\
Kerr-Sen & $r_\alpha$ & $0<r_\alpha<2$ \\
Ghosh-Kumar & $g^2$ & $0<g^2<5$ \\
Kazakov-Solodukhin & $b^2$ & $0<b^2<2$ \\
Ghosh regular & $h$ & $0<h<1$ \\
Tinchev & $j$ & $0<j<2$ \\
%Einstein-Born-Infeld & $Q^2$ & $0<Q^2<1$ \\
Balart-Vagenas & $q^2$ & $0<q^2<1$ \\
\hline\hline
\end{tabular}
\end{table}

All eleven deformation parameters are positive, $\delta>0$, and for some of the metrics, theory also provides an upper bound (see Sec .~\ref {sec:2}). Hence, we use a uniform prior on each deformation parameter, restricted to $0<\delta<\delta_{\rm max}$. Here $\delta_{\rm max}$ is the theoretical upper bound where one exists, else its a chosen cutoff value (in most cases, it is 1). The bounds are listed in Table~\ref{tab:deltapriors}. They are the similar as those used in Ref.~\cite{Zhao:2025mwq}, but we enforce them through the prior during sampling.

\section{\label{sec:4} Results: Constraints on the deformation parameters}

\begin{figure*}[ht]
\centering
\includegraphics[width=\textwidth]{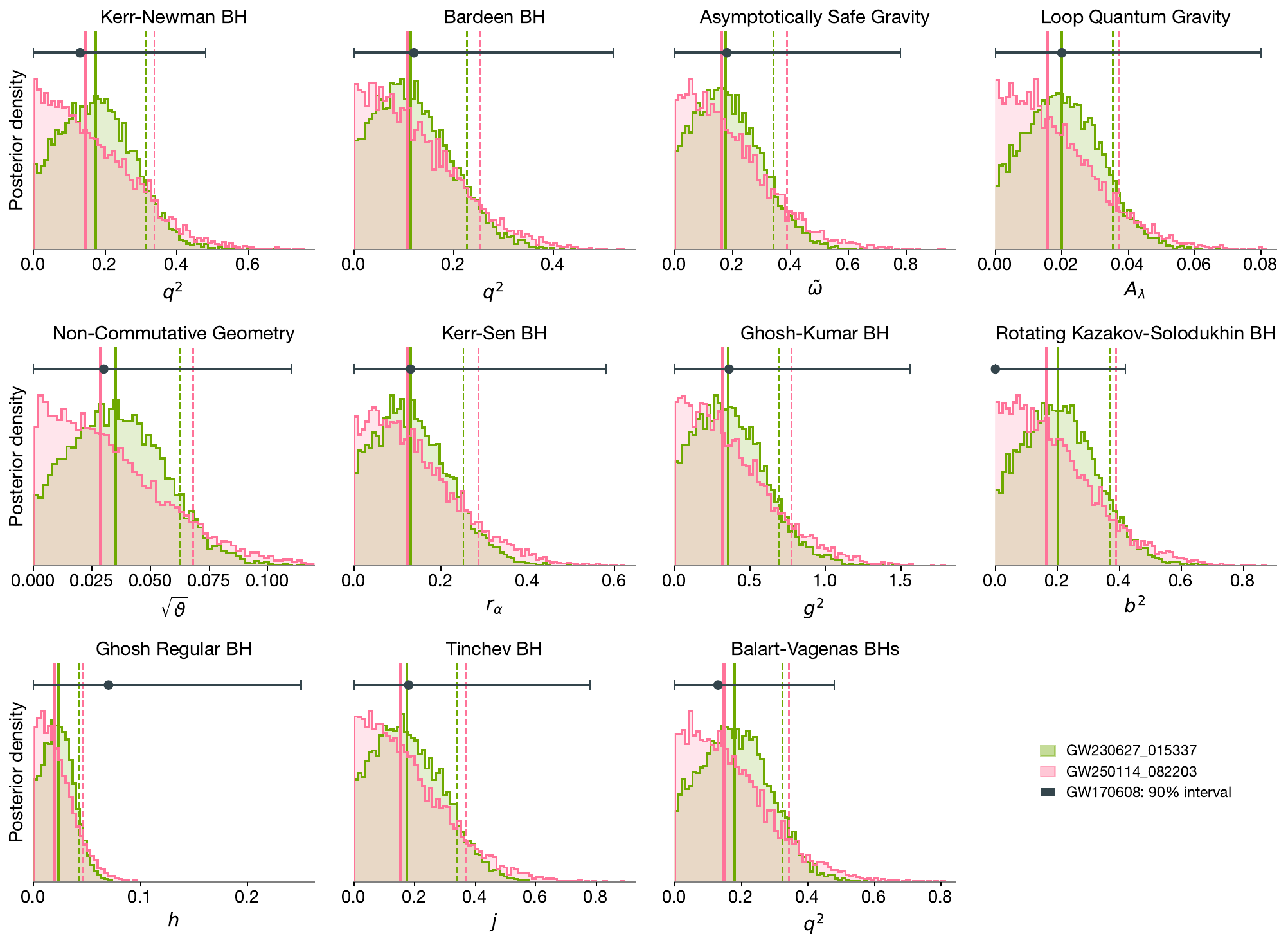}
\caption{Histograms of the posterior distributions of the deformation parameters of the eleven BH spacetimes, for GW230627\_015337 (green) and GW250114\_082203 (pink). For each event, the solid vertical lines represent the medians, and the dashed vertical lines mark the 90\% credible upper limits. The dark grey horizontal bar, with a dot at its center, shows the median and the 90\% interval obtained from GW170608 in Ref.~\cite{Zhao:2025mwq}.}
\label{fig:violins}
\end{figure*}

Our constraints on the eleven deformation parameters are summarized in Fig.~\ref{fig:violins}, which shows the histograms of the posterior distributions of the deformation parameters for GW230627\_015337 (in green) and GW250114\_082203 (in pink). The medians and the 90\% intervals are also represented with solid and dashed vertical lines in respective colors. In all cases, the posteriors are consistent with the Kerr value $\delta=0$. The 90\% interval obtained from GW170608 in Ref.~\cite{Zhao:2025mwq} are also shown with The dark grey horizontal bars in each panel for comparison. Table~\ref{tab:results} lists the 90\% credible upper limits, along with the GW170608 bounds of Ref.~\cite{Zhao:2025mwq} and the available X-ray results. Table~\ref{tab:EHT} gives the GW bounds from our analysis at $1\sigma$ and $2\sigma$, so that they can be compared on equal terms with the constraints from EHT.

\begin{table*}[ht]
\caption{Summary of the constraints on the deformation parameters of the eleven BH spacetimes. All GW constraints are upper limits at the 90\% credible level. The GW170608 column reports the bounds obtained in  Ref.~\cite{Zhao:2025mwq}. The GW230627\_015337 and GW250114\_082203 columns are the results of this work. The last column shows the constraints from X-ray reflection spectroscopy at the 90\% confidence level \cite{Zhou:2020eth,Tripathi:2021rwb}. Blank cells mean that no study constraining that metric is available. $\dagger$ This bound on the Bardeen $q$ is at $3\sigma$ and is from the thermal spectrum of the accretion disk of Cygnus~X-1, not from X-ray reflection spectroscopy \cite{Bambi:2014nta}.}
\label{tab:results}
\centering
\begin{tabular}{lcccc}
\hline\hline
BH metric & GW170608 & GW230627\_015337 & GW250114\_082203 & X-rays (90\%) \\
\hline
Kerr-Newman & $q^2<0.48$ & $q^2< 0.31$   & $q^2<0.34$   & \\
Bardeen & $q^2<0.52$ & $q^2<0.23$   & $q^2<0.25$   & $q^2<0.17^\dagger$ \\
Asymptotically safe gravity & $\tilde\omega<0.78$ & $\tilde\omega<0.34$   & $\tilde\omega<0.39$   & $\tilde\omega<0.05$ \\
Loop quantum gravity & $A_\lambda<0.08$ & $A_\lambda< 0.03$   & $A_\lambda<0.04$   & \\
Non-commutative geometry & $\sqrt{\vartheta}<0.11$ & $\sqrt{\vartheta}< 0.06$   & $\sqrt{\vartheta}< 0.07$   & \\
Kerr-Sen & $r_\alpha<0.58$ & $r_\alpha<0.25$   & $r_\alpha<0.29$   & $r_\alpha<0.011$ \\
Ghosh-Kumar & $g^2<1.56$ & $g^2<0.69$   & $g^2<0.77$   & \\
Kazakov-Solodukhin & $b^2<0.42$ & $b^2<0.37$   & $b^2<0.39$   & \\
Ghosh regular & $h<0.25$ & $h<0.04$   & $h<0.05$   & \\
Tinchev & $j<0.78$ & $j<0.34$   & $j<0.37$   & \\
%Einstein-Born-Infeld & $Q^2<0.48$ & $Q^2<$   & $Q^2<$   & \\
Balart-Vagenas & $q^2<0.48$ & $q^2<0.32$   & $q^2<0.34$   & \\
\hline\hline
\end{tabular}
\end{table*}

\begin{table*}[ht]
\caption{Comparison between the GW constraints of this work and the constraints from BH imaging of Sagittarius~A$^*$ with the EHT~\cite{EventHorizonTelescope:2022xqj,Vagnozzi:2022moj,EventHorizonTelescope:2020qrl,Afrin:2022ztr}, at $1\sigma$ and $2\sigma$ intervals. All entries are upper limits on the deformation parameters. 'Unconstrained' means that the shadow size is consistent with the EHT observations for all values of the parameter. Blank cells mean that no study constraining that metric is available.}
\label{tab:EHT}
\centering
\begin{tabular}{lccc}
\hline\hline
BH metric &  GW230627\_015337 ($1\sigma$, $2\sigma$) & GW250114\_082203 ($1\sigma$, $2\sigma$) & EHT ($1\sigma$, $2\sigma$) \\
\hline
Kerr-Newman & $q^2<0.23,0.36$     & $q^2<$ 0.22,0.41   & $q^2<$0.64, 0.90 \\
Bardeen & $q^2<$ 0.15,0.26   & $q^2<$ 0.16,0.31   & unconstrained, unconstrained \\
Asymptotically safe gravity & $\tilde\omega<0.24,0.40$     & $\tilde\omega<$ 0.24,0.47   & $\tilde\omega<$ 0.9, unconstrained \\
Loop quantum gravity & $A_\lambda<0.026,0.041$     & $A_\lambda< 0.023, 0.045$   & $A_\lambda<$0.082, 0.183 \\

Non-commutative geometry & $\sqrt{\vartheta}<0.05,0.07$     & $\sqrt{\vartheta}<0.04,0.08$   & $\sqrt{\vartheta}<$0.14, 0.20 \\
Kerr-Sen & $r_\alpha<0.17,0.29$    & $r_\alpha<0.18,0.35$   & $r_\alpha<$0.36, 0.56 \\
Ghosh-Kumar & $g^2<0.47,0.80$     & $g^2<0.47,0.94$   & $g^2<$1.96, 2.56 \\

Kazakov-Solodukhin & $b^2<0.26,0.42$      &  $b^2<0.24,0.48$   & $l<0.2, 1$ \\
Ghosh regular & $h<0.03,0.05$    & $h<0.03,0.06$    & $h<$ 0.32, 0.5 \\
Tinchev & $j<0.24,0.39$     & $j<0.23,0.45$     & \\
%Einstein-Born-Infeld  $Q^2<$  ,   & $Q^2<$ ,   & \\
Balart-Vagenas & $q^2<0.23,0.36$      & $q^2<0.21,0.42$    & \\
\hline\hline
\end{tabular}
\end{table*}

Between the two new events, GW230627\_015337 gives the tighter bound for every metric. The 90\% limits from GW250114\_082203 are weaker by a nearly uniform margin across all cases. The medians of these posterior distributions are comparable for the two events, and those of GW250114\_082203 are generally lower, since its posteriors are more sharply peaked at zero but have heavier tails. The loudest event ever detected does not give the best bounds should not surprise us. With a total mass of $\sim 60\,M_\odot$, only a short stretch of its inspiral lies in the detectors' sensitive band, and a large part of its SNR comes from the merger and ringdown, which our inspiral-only analysis does not use. In contrast, GW230627\_015337, with a total mass of $\sim 14\,M_\odot$, has a much longer inspiral.

First we compare our results against GW170608. At the 90\% level, the new bounds are tighter for all eleven metrics. The improvement ranges across metrics from marginal to substantial. For the five metrics in which the deformation parameters enter at 2PN (Bardeen, asymptotically safe gravity, Kerr-Sen, Ghosh-Kumar, and Tinchev), the bounds improve by about a factor of two. Among the 1PN metrics, the gains are more modest, about $1.4$--$1.5$ for Kerr-Newman and Balart-Vagenas, $1.6$--$1.8$ for non-commutative geometry, and a factor of two to three for loop quantum gravity. The Kazakov-Solodukhin parameter $b^2$ improves only marginally. The Ghosh regular parameter $h$ is the standout, with a bound lower by a factor of five to six.

%First we compare our results against GW170608. At the 90\% level, the new bounds are tighter for ten of the eleven metrics. The exception is the rotating Kazakov-Solodukhin deformation parameter $b^2$. The upper bound from GW230627\_015337 ($0.42$) is the same as the bound obtained from GW170608, and GW250114\_082203 is marginally weaker ($0.47$). This is less worrying than it looks. The $b^2$ posterior of Ref.~\cite{Zhao:2025mwq} is sharply peaked at zero but has a long tail that extends to $b^2\simeq 1.3$--$1.4$, whereas our posteriors die out beyond $b^2\simeq 0.8$ (see Fig.~\ref{fig:violins}). A comparison of the 90\% limit is blind to this difference, but a higher credible level is not. At 99\% (or $3\sigma$), our constraints on $b^2$ would be tighter than the constraint inferred by GW170608.

%The improvement in the constraints with respect to GW170608 varies across metrics, ranging from a modest refinement to a substantial tightening of the bounds. For the five metrics, where the deformation parameters enter at 2PN (Bardeen, asymptotically safe gravity, Kerr-Sen, Ghosh-Kumar, and Tinchev), the improvement is around a factor of two. Among the metrics where the deformation is in 1PN, the improvements in the bounds are modest. Kerr-Newman and Balart-Vagenas improve by about $1.3$, non-commutative geometry by about $1.6$, and loop quantum gravity by a factor of two. The Ghosh regular deformation parameter $h$ is the standout, with a bound lowered by a factor of about five. 

The X-ray bounds are numerically smaller than ours, where they exist. For asymptotically safe gravity, the limit from GRS~1915+105, $\tilde\omega<0.05$~\cite{Zhou:2020eth}, is smaller than ours by a factor of about seven. For Kerr-Sen, the limit from EXO~1846--031, $r_\alpha<0.011$~\cite{Tripathi:2021rwb}, is smaller than our bound by more than an order of magnitude. The $3\sigma$ bound on the Bardeen $q^2$ from the thermal spectrum of Cygnus~X-1~\cite{Bambi:2014nta} is also smaller than ours. GWs have therefore overtaken the EHT for these metrics, while the X-ray bounds are still numerically smaller, in line with our findings for the Johannsen parameter $\alpha_{13}$ in Ref.~\cite{Das:2026zyt}. These comparisons should be made with care, since the confidence levels differ in some cases and the X-ray bounds rely on the modeling assumptions discussed in Sec.~\ref{sec:5}. 

Table~\ref{tab:EHT} shows the EHT bound along with our GW bounds. Our $1\sigma$ and $2\sigma$ limits are tighter. For Kerr-Newman, Loop quantum gravity, non-commutative geometry, and Ghosh-Kumar, the gain is a factor of two to five. It is smaller in the Kerr-Sen case but increases by nearly an order of magnitude for the Ghosh regular case. For the Bardeen metric, the EHT data leave the parameter unconstrained, and for asymptotically safe gravity at $2\sigma$, whereas GWs give finite bounds~\cite{EventHorizonTelescope:2022xqj,Vagnozzi:2022moj,Afrin:2022ztr}.

%The X-ray results lead to the opposite conclusion, where they exist. For asymptotically safe gravity, the reflection-spectroscopy limit from GRS~1915+105, $\tilde\omega<0.05$~\cite{Zhou:2020eth}, is stronger than ours by a factor of about seven. For Kerr-Sen, the limit from EXO~1846--031, $r_\alpha<0.011$~\cite{Tripathi:2021rwb}, beats our bound by more than an order of magnitude. The $3\sigma$ bound on the Bardeen $q^2$ from the thermal spectrum of Cygnus~X-1~\cite{Bambi:2014nta} is also tighter than ours, even though it was obtained at a higher confidence level. GWs have overtaken the EHT for these metrics, but not yet the X-ray data, in line with our findings for the Johannsen parameter $\alpha_{13}$ in Ref.~\cite{Das:2026zyt}. The confidence levels of the three probes differ, so these comparisons are best read as statements about orders of magnitude. 

One feature of Fig.~\ref{fig:violins} is that for several metrics, the posterior medians from GW170608, GW230627\_015337, and GW250114\_082203 are the same, or nearly so. This holds, for example, for the Bardeen, asymptotically safe gravity, Kerr-Sen, Ghosh-Kumar, and Tinchev parameters. Taken at face value, three independent events agreeing on a small non-zero value is just what one would expect if every BH carried the same hair, ie., if the deformation parameter were universal. We do not claim this. The posteriors are consistent with zero. The median of a positive-definite posterior depends on its width and on the prior boundary. Moreover, three events analyzed with different waveform models and methods, are far too few to say anything about universality of these deformation parameters. A proper test would include a hierarchical analysis over many events~\cite{Isi:2019asy}, which infers the population distribution of the deformation parameter and asks whether it is compatible with a delta function at zero, a non-zero constant, or varies across sources. We have begun to explore population-level tests of this type in Ref.~\cite{Das:2026vza}, and extending them to the metrics studied here could be a natural next step.

%We note that the constraints in Ref.~\cite{Zhao:2025mwq} were derived from GW170608 data using the \textsc{SEOBNRv4P} waveform model by mapping the LVK posteriors of the ppE parameters to the deformation parameters. Our modified waveform model is instead based on \phXPHM following Ref.~\cite{Das:2026zyt}, and the deformation parameters are sampled directly. \comment{IDK if it's a good idea to point this out though.}

\section{Discussion} \label{sec:5}

In this work, we have constrained eleven BH spacetimes beyond Kerr using the inspiral phase of two binary BH mergers, GW230627\_015337 and GW250114\_082203. The leading-order non-Kerr phase correction of each metric was implemented directly in the \phXPHM waveform model, and the deformation parameter was sampled together with the other binary parameters. For all eleven metrics, the posteriors are consistent with the Kerr value $\delta=0$, and we obtain upper limits on the deformation parameters at the 90\% credible level (Table~\ref{tab:results}) as well as at $1\sigma$ and $2\sigma$ (Table~\ref{tab:EHT}). All deformation parameters are positive by construction, so the posterior distributions accumulate close to zero, and the median of each distribution is necessarily above zero. This is due to the one-sided priors and does not indicate a deviation from Kerr. Hence, the relevant quantity is the upper limit, which is significantly below the upper edge of the prior range in every case, so the bounds are set by the data and not by the prior cutoffs listed in Table~\ref{tab:deltapriors}. 
 
Our 90\% bounds improve on those obtained from GW170608 in Ref.~\cite{Zhao:2025mwq} for all eleven metrics, typically by a factor of 2. The gain is marginal for the Kazakov-Solodukhin metric and largest for the Ghosh regular case. It is a clear indication that our results provide tighter constraints on these spacetimes. There are two reasons for this. The first is the better data. GW230627\_015337 has a long inspiral in the detectors' band, and GW250114\_082203 has the highest SNR observed so far. The second is the sampling setup. The deformation parameter is sampled directly with the binary parameters in our Bayesian inference setup. In contrast, the earlier bounds were obtained by mapping the LVK posteriors to the ppE parameters at different PN orders for each metric. We emphasize that the comparison is not made under identical modeling assumptions, since the GW170608 analysis used the \textsc{SEOBNRv4P} waveform model, and part of the difference may arise from waveform and prior choices.

Tables~\ref{tab:results} and \ref{tab:EHT} compare our GW constraints with the existing EM constraints reported in the literature. Where an EHT bound exists, our GW bounds are numerically smaller. For the Bardeen metric, GWs provide a finite bound, whereas the EHT data leave the parameter unconstrained. In contrast, the X-ray bounds on asymptotically safe gravity and Kerr-Sen are smaller than ours by up to an order of magnitude. However, the X-ray constraints rely on a number of assumptions and systematic uncertainties are difficult to estimate because they vary from source to source (see Ref.~\cite{Bambi:2022dtw} for a review of these uncertainties). The quoted uncertainties are statistical and do not include systematic errors arising from modeling simplifications. Moreover, X-ray tests can provide stringent constraints only in the case of fast-rotating BHs, while X-ray constraints are usually very weak for slow-rotating BHs. The assumptions underlying GW tests differ. We keep only the leading-order phase correction, and the effective one-body description is assumed to hold. The two probes test different systems and have different systematic uncertainties, so they should be regarded as complementary. The fact that all of them are consistent with Kerr is already a non-trivial result.

It is interesting that GW250114\_082203, despite its much higher SNR, does not give tighter bounds than GW230627\_015337. In several cases, it gives slightly weaker constraints. This is expected for an inspiral-only analysis. GW250114\_082203 is a heavy system, with a total mass of about $60\,M_\odot$. Only a short part of its inspiral lies within the sensitive bands of the detectors. Most of its SNR is accumulated near the merger and ringdown, which our method does not use. GW230627\_015337, with a total mass of about $14\,M_\odot$, has many more inspiral cycles in the sensitive band. For our test or similar inspiral-based tests, a low-mass event with moderate SNR can therefore be as informative as a very loud and heavy event. The ideal sources for this kind of test are low-mass binaries detected at high SNR. We expect the next observing runs and the next generation of detectors will produce many such events.

Our analysis has other limitations. We assume that the dissipative sector is described by GR, as in Ref.~\cite{Zhao:2025mwq}. We use quasi-circular waveforms. This is reasonable, since there is no evidence of orbital eccentricity in either event. The effect of a small eccentricity was found to be subdominant for GW170608 in Ref.~\cite{Zhao:2025mwq}. 

Each event is analyzed separately, with both BHs described by an effective deformation. This points towards the most natural extensions of our work. If the deformation parameter is the same for all BHs, the likelihoods of different events can be combined, and the bound would be considerably tighter than any single event analysis. A hierarchical analysis can go further and test whether the parameter is universal or source-dependent, as we have explored for the Johannsen metric in Ref.~\cite{Das:2026vza}. In the case of the metrics studied here, such an analysis would also clarify whether the similar medians observed across several metrics are merely a statistical artifact of a one-sided prior. Including higher-order PN corrections and the merger and ringdown will also improve sensitivity, particularly for heavy and loud events such as GW250114\_082203. With the larger catalogs from the upcoming observing runs and the next generation of detectors, we expect the GW bounds on these metrics to improve significantly. 

%Our results rely on a few simplifying assumptions. We retain only the leading-order phase correction for each metric and take the dissipative sector to be that of GR, as in Ref.~\cite{Zhao:2025mwq}. This is a modeling assumption, since the underlying theories may also modify the energy flux. Also, the waveform model is quasi-circular, and we have not repeated the eccentricity study of Ref.~\cite{Zhao:2025mwq}, since neither GW230627 nor GW250114 shows any evidence of orbital eccentricity []. The earlier study~\cite{Zhao:2025mwq} had already found its effect to be subdominant for GW170608. Each event is analyzed separately, with both BHs described by an effective deformation. This points towards the most natural extensions of our work. If the deformation parameter is universal, ie, if every BH carries the same additional hair, the likelihoods of individual events can be multiplied, and the combined bound will be considerably tighter than that from any single event. A hierarchical analysis would go further. It would infer the population distribution of the deformation parameter, allow it to vary from source to source, and test whether the catalog as a whole infers a non-zero value. A similar study of the Johanssen metric was carried out in Ref.~\cite{Das:2026vza}. On the other hand, extending the phase corrections to higher PN orders and including the merger and ringdown would improve the results, especially for heavy and loud events like GW250114, where most of the SNR is accumulated close to merger.

\begin{acknowledgments}
This work is supported by the National Natural Science Foundation of China (NSFC) under Grant Nos. 12347103, 12547104, and W2611007, and University of Chinese Academy of Sciences Project No. E6EQ6601X2. The manuscript is based upon work supported by NSF's LIGO Laboratory, which is a major facility fully funded by the National Science Foundation (NSF), as well as the Science and Technology Facilities Council (STFC) of the United Kingdom, the Max-Planck-Society (MPS), and the State of Niedersachsen/Germany for support of the construction of Advanced LIGO and construction and operation of the GEO600 detector. Additional support for Advanced LIGO was provided by the Australian Research Council. Virgo is funded through the European Gravitational Observatory (EGO), by the French Centre National de Recherche Scientifique (CNRS), the Italian Istituto Nazionale di Fisica Nucleare (INFN) and the Dutch Nikhef, with contributions by institutions from Belgium, Germany, Greece, Hungary, Ireland, Japan, Monaco, Poland, Portugal, Spain. KAGRA is supported by the Ministry of Education, Culture, Sports, Science and Technology (MEXT), Japan Society for the Promotion of Science (JSPS) in Japan; National Research Foundation (NRF) and the Ministry of Science and ICT (MSIT) in Korea; Academia Sinica (AS) and National Science and Technology Council (NSTC) in Taiwan. \\
\end{acknowledgments}

%\appendix

%\section{Bayesian Inference Framework}
%\label{sec:A}

\clearpage
\bibliography{references}

\end{document}